# Asymmetric rise in AI use during reviewer–author exchanges and shifts in peer review content and diversity

Ke Dong[1,+], Chenghua Jia[1,+], Yi Bu[2], An Zeng[3,*], Yanmeng Xing[1,*]

[1] Data Management Innovation Research Center, Nanjing University, Suzhou, China
[2] Department of Information Management, Peking University, Beijing, China
[3] School of Systems Science, Beijing Normal University, Beijing, China
[+] These authors contributed equally to this work.
[*] Corresponding authors: anzeng@bnu.edu.cn; yanmengxing@nju.edu.cn

## Abstract

Peer review determines which scientific claims are accepted, shapes the pace of scientific progress and influences researchers’ careers. While artificial intelligence (AI) is widely perceived to be spreading through it, how far AI has entered peer review, whether through reviewers or authors, and with what consequences, has not been systematically understood. We built a record of 652,900 pairs of reviewer questions and author responses across review rounds from the publicly available review files of *Nature Communications* (2017–2025) and estimated the fraction of text generated or substantially modified by AI on both sides. Since large language models became widely available, this fraction in reviewer comments has risen sharply to 14.24% in 2025, yet detectable AI use in author responses has remained below 2%. Reviewers of the same paper increasingly differ in AI use, which allowed us to compare them within the same peer review file. We find that reviewers with higher AI use raised more questions than co-reviewers with lower AI use, but pairs of such reviewers consistently raised more similar questions, reducing the diversity of reviewer concerns. Meanwhile, higher-AI reviewers’ questions leaned toward general evaluation criteria rather than manuscript-specific details, and their first-round comments were less positive. For editors, these results indicate that inviting more reviewers may add fewer independent perspectives when reviewers rely on AI, and that AI-assisted reviews could increase the burden on authors. These effects may slow scientific progress and even undermine the credibility of traditional peer review. This study provides an initial basis for monitoring these changes.

## Introduction

Peer review is the principal means by which scientific claims are evaluated before publication, and its outcomes determine which findings are published and influence researchers’ careers[1]. In most journals, several experts examine a manuscript independently, and their judgments often differ[2,3], so that the reports bring different knowledge and concerns to the same work. The evaluation also proceeds as an exchange, in which reviewers raise questions and authors answer them in a point-by-point response, commonly called a rebuttal[4]. The wording of these responses has been associated with the number and tone of the comments that reviewers make in return[5]. Both the independent assessment and the exchange depend on the time that reviewers and authors invest. The number of published articles has grown faster than the number of active researchers[6], and reviewers alone were estimated to have spent more than 100 million hours on journal peer review in 2020[7,8], mostly as unpaid expert work[9].

Since the release of ChatGPT in November 2022, large language models (LLMs) have spread rapidly through scientific writing[10,11], and scientists who adopted them have increased their output of manuscripts[12]. Checking AI-assisted submissions has been argued to make publishing slower and more expensive[13]. For peer review, AI has been discussed both as a way to reduce reviewer workload and as a threat to review quality[14–16]. LLM-generated reviews partly overlap with human reviews[17] and have been rated above high-quality human reviews[18]. At the same time, they focus on technical details peripheral to a paper’s contribution[19] and are biased by information about the authors[20]. Publishers have issued policies that restrict reviewers’ use of AI, although these policies differ in scope[21,22]. Nevertheless, survey studies indicate that more than half of reviewers have used AI tools, often against these policies[23,24].

Text-based measurements, which do not rely on self-report, have mainly concerned reviewer reports at computer science conferences, with recent studies also covering journals[25,26]. At four such conferences, 6.5–16.9% of review text was estimated to have been substantially modified by LLMs[27], and later studies examined how AI-assisted reviews differ in their scores and content[28,29]. Evidence on the author side is scarcer. Some authors have even hidden prompts in their manuscripts that instruct AI tools to write positive reviews[30,31], and authors trust AI reviews less than human ones[32].

However, peer review is an exchange between reviewers and authors, and most of these studies examine only one side of it. Because AI use in author responses has rarely been measured, it remains unclear whether AI enters peer review mainly through reviewers or through authors, although an imbalance between the two sides could shift the effort of the exchange onto authors[33]. Apart from review scores[28], existing measurements rarely compare reviewers of the same manuscript who differ in AI use, even though peer review relies on several independent judgments. Nor do they follow how questions are answered and how the tone of the exchange develops across rounds[5]. In this context, we ask three questions. Does AI enter peer review mainly through reviewers or through authors? Do reviewers of the same manuscript differ in their use of AI? How is AI use related to the number, similarity and content of reviewer questions and to the tone of the exchange across rounds?

To answer these questions, we built a record of peer review from *Nature Communications*, which has published peer review files since 2016, initially for authors who opted in and for all research articles submitted from November 2022 onward[34]. Review files from this and other journals have been used to study reviewer behavior, the language of reviews and rebuttals, disagreement among reviewers and the relation between review content and later impact[5,35–40]. We divided the review files of 22,123 papers published in 2017–2025 into rounds, reviewers and 652,900 pairs of reviewer questions and author responses, and labeled each question by type and by the part of the manuscript it addresses. Estimating the share of AI-assisted text separately for the two sides showed that detectable AI use rose mainly in reviewer comments and remained low in author responses. At the level of individual reviewers, the estimates showed that co-reviewers of the same manuscript often use AI to different degrees. We used this variation to compare reviewers of the same paper, which holds the manuscript, its field, its editor and the time of review constant, and examined how AI use relates to the number, similarity and content of their questions. Our main finding is that reviewers with higher AI use asked more questions than their co-reviewers, yet two such reviewers of the same manuscript asked more overlapping questions and thus raised less diverse concerns. We also traced how the tone of reviews and rebuttals changed across review rounds. This study systematically reveals how AI enters the evaluation of science and indicates that, although it may make reviewing more efficient, it could also place heavier demands on authors and narrow the range of perspectives that inform editorial decisions.

# Results

## A question-level record of reviewer comments and author rebuttals

The analysis draws on a sample of 22,123 of the 50,922 papers with a peer review file that *Nature Communications* published between 2017 and 2025. In this random sample, each year is represented in proportion to its share of these papers (Fig. 1). We then extract the text and use an LLM to identify review rounds and reviewers, and pair each reviewer question with the corresponding author response, which gives 652,900 question–response pairs. Each pair is linked to its review round and reviewer, and to the publication year and field of the paper, which are taken from OpenAlex.

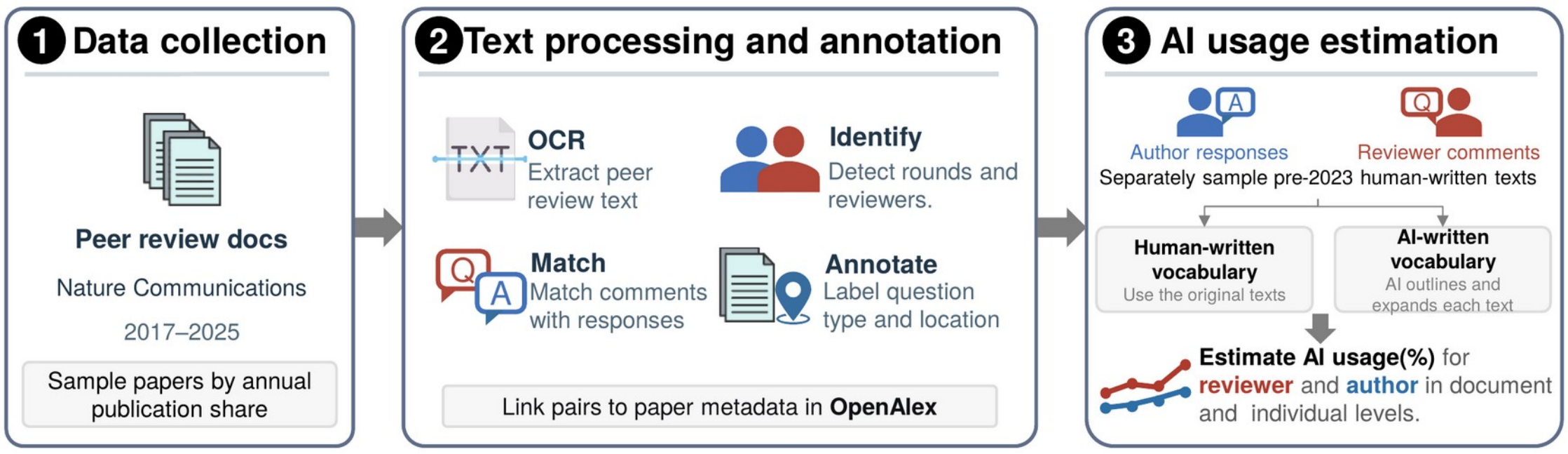

**Figure 1. Data processing and AI share estimation.** (1) Data collection. Of the 50,922 papers published in *Nature Communications* between 2017 and 2025 with a peer review file, 22,123 are sampled. Each year is represented in proportion to its share of publications. (2) Text processing and annotation. After the text is extracted, an LLM identifies review rounds and reviewers, pairs each reviewer question with the corresponding author response (652,900 pairs), and labels each question by type and location. The records are linked to paper metadata from OpenAlex, including publication year and field. (3) AI share estimation. Reference corpora are built for reviewer comments and author responses from 2,473 papers published before 2023. The original texts serve as human-written text, and an LLM extracts an outline from each original text and expands it into a full text to form the AI-generated text. The AI share is then estimated at the paper level and at the reviewer level.

The share of AI-assisted text in reviewer comments and author responses (hereafter the AI share) is estimated with a distributional maximum-likelihood method calibrated on AI-generated text[10,27]. This method compares the word frequencies of a set of texts with those of human-written and AI-generated texts. It relies on systematic differences between AI-generated and human-written text[41]. We build two reference corpora, one for reviewer comments and one for author responses, because the two text types serve different purposes and therefore differ in vocabulary. Reviewer comments and author responses from 2,473 papers published before 2023, when LLMs were not yet widely available, serve as human-written text. Each corpus combines these texts with AI-generated versions that an LLM wrote from their outlines. The AI share is estimated at the paper level for both reviewer comments and author responses, and at the individual-reviewer level for reviewer comments (Methods).

## AI-assisted text rises sharply in reviews, stays low in rebuttals and diverges among co-reviewers

Before LLMs became widely available, the AI share of reviewer comments stays low and nearly constant, between 4.61% and 5.13% for papers published in 2017–2022 (Fig. 2A). This level can be taken as the baseline of the method, because few reviewers could have used LLMs at that time. The share then rises to 14.24% in 2025. Papers are published several months after review, so many papers published in 2023 went through review at least partly before LLMs became widely available, which may explain the modest rise in 2023 (5.99%). Reviewer-level estimates mirror this rise but are consistently higher, increasing from 7.84% in 2017 to 17.92% in 2025.

On the author side, the AI share has stayed low. It ranges between 0.89% and 1.26% from 2017 to 2023 and reaches 1.81% in 2025. Among the 12,843 papers published in 2023–2025, most papers have little or no detectable AI-assisted text in their author responses, whereas the AI share of their reviewer comments is often much higher and exceeds 30% in some papers (Fig. 2B). Reviewer comments have a higher AI share than author responses in all 13 research fields (Fig. 2D). The AI share of reviewer comments is highest in engineering, computer science, energy and materials science and lowest in earth and planetary sciences. These differences are consistent with AI-assisted research concentrating in data-rich fields[42].

The rise on the reviewer side is not shared evenly among the reviewers of a paper. For each paper, we measure this as the gap between the highest and the lowest reviewer-level AI share. From 2023 to 2025, the distribution of this gap shifts toward larger values. Fewer papers have gaps below about 20 percentage points, and more papers have gaps of 30 percentage points or more (Fig. 2C). The gap is also larger in papers with three reviewers, whose distribution lies further toward large values than that of papers with two reviewers (Fig. 2C, inset). Reviewers of the same paper can therefore differ substantially in their AI use.

## Reviewers with higher AI use raise more questions, and their questions are less diverse

The widening gap between co-reviewers allows reviewers of the same paper who differ in AI use to be compared directly. To examine how reviewer AI use relates to the questions that reviewers raise, we compare first-round reviewer comments in 2023–2025 in two complementary ways (Methods). Within peer review files, we compare reviewers in the third quartile of the AI share (high-AI reviewers, labeled High in the figures) with those in the first quartile (low-AI reviewers, labeled Low) of the same file ($n$ = 4,699 files).

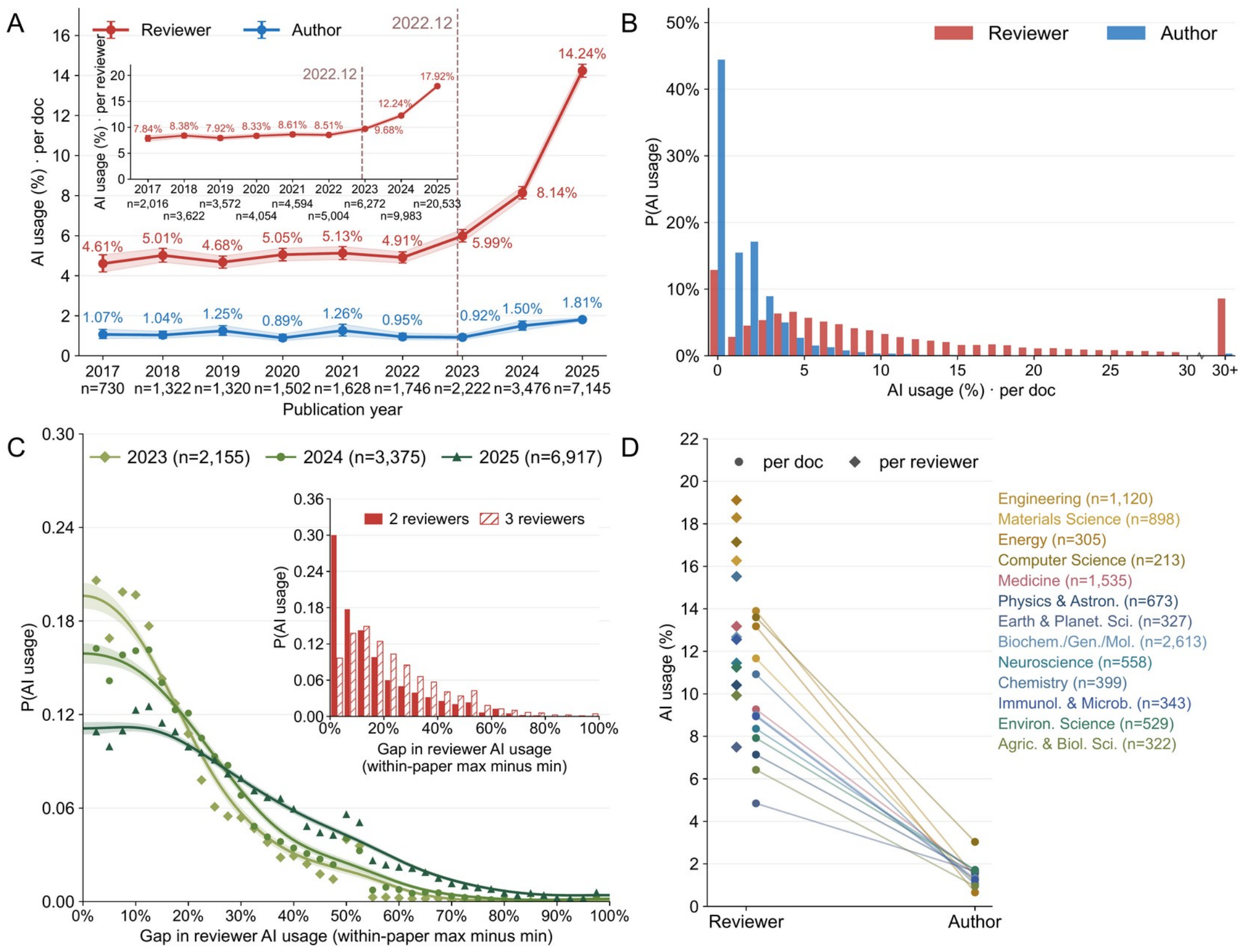

**Figure 2. AI use in peer review.** **A**, Annual mean AI share of reviewer comments and author responses per paper in 2017–2025, estimated with separate reference corpora for the two text types. The inset shows the annual mean AI share estimated for individual reviewers. Error bars indicate 95% confidence intervals from 5,000 bootstrap resamples. The vertical dashed line marks December 2022, shortly after the public release of ChatGPT. **B**, Distributions of the AI share of reviewer comments and author responses per paper for the 12,843 papers published in 2023–2025. **C**, Annual distributions of the gap in reviewer AI share, defined as the highest minus the lowest reviewer-level AI share in the same paper, 2023–2025. Curves show Gaussian kernel estimates with reflection at the boundaries, and shading indicates pointwise 95% confidence bands from 5,000 bootstrap resamples. The inset compares papers with exactly two and exactly three reviewers. **D**, Mean AI share by field. Circles indicate means per paper for reviewer comments and author responses, and diamonds indicate means per reviewer. Fields are taken from OpenAlex.

Between peer review files, we compare files whose reviewer comments contain no detectable AI-assisted text ($n = 1,868$) with files whose reviewer comments show clear AI use, defined as a reviewer AI share between the median of positive values in 2017–2022 and the 80th percentile of positive values in 2023–2025 (the high group, $n = 5,450$). The lower bound sets aside files whose small positive shares lie within the baseline of the method seen in 2017–2022, so that the comparison contrasts files with AI use and files without detectable AI use. Files above the upper bound form a separate extreme group, so that a small number of reviews written largely by AI do not dominate the comparison (Methods).

The clearest difference lies in how many questions reviewers raise. Within peer review files, high-AI reviewers raise 9.19 questions on average, compared with 8.45 for low-AI reviewers ($P < 0.001$; Fig. 3A). Their comments are correspondingly longer, at 489.6 against 458.8 words ($P < 0.001$; Fig. 3B), while the length of each question does not differ significantly (62.1 against 62.9 words, $P = 0.447$; Fig. 3C).

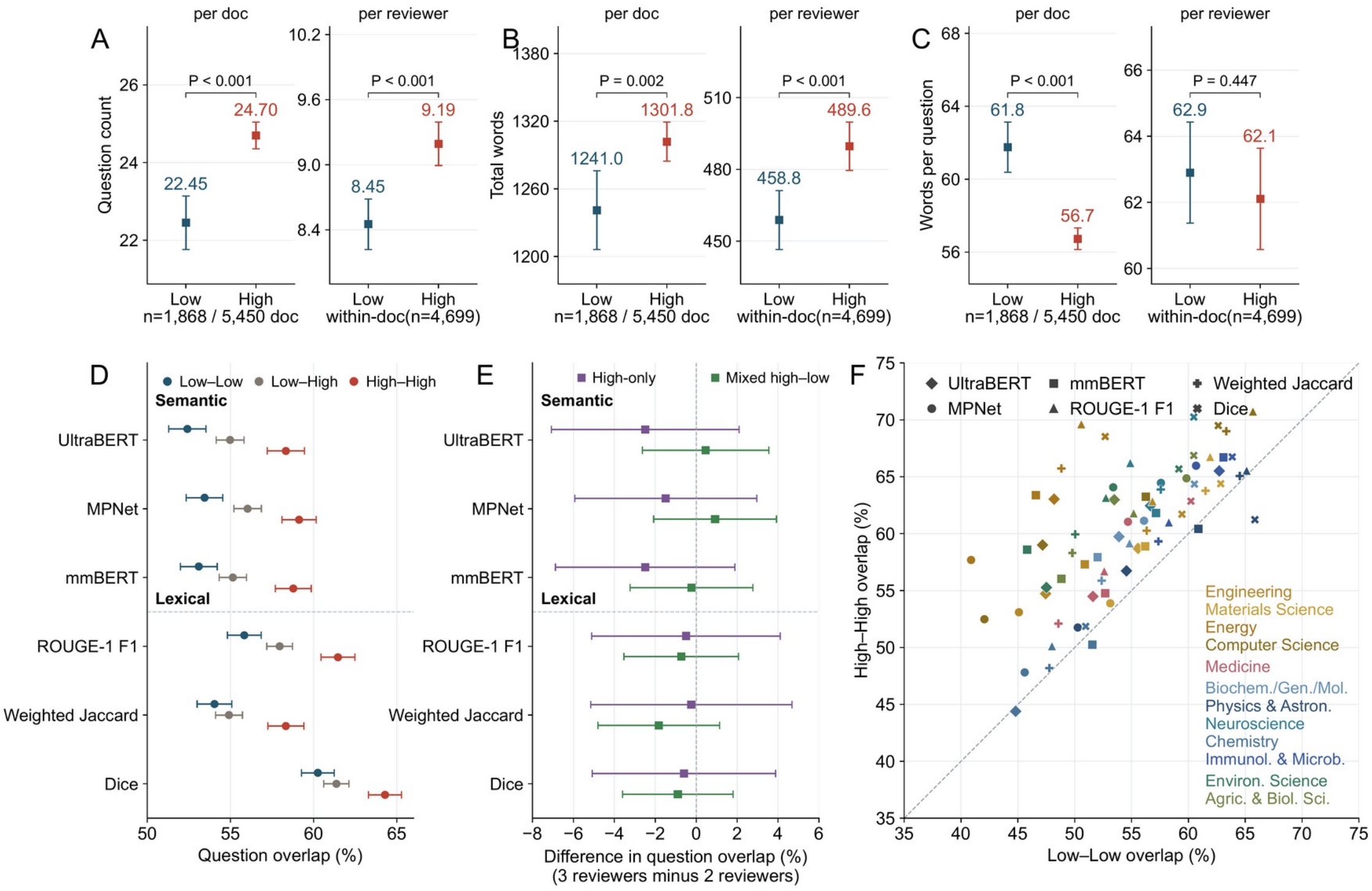

**Figure 3. Number of reviewer questions and overlap between reviewers.** **A–C**, Number of questions (A), total words (B) and words per question (C) in first-round reviewer comments, 2023–2025. Left panels compare values per peer review file for files in the high group with files whose reviewer comments contain no detectable AI-assisted text. Right panels compare, within the same peer review file, high-AI and low-AI reviewers (High and Low), defined as reviewers in the third and first quartiles of reviewer-level AI share in first-round comments. **D**, First-round question overlap between reviewers of the same paper (2023–2025) on three semantic and three lexical measures. Overlap is the percentage of a reviewer’s questions for which the other reviewer raised a question with similarity at or above a fixed threshold, averaged over the two reviewers (Methods). The analysis includes 3,188 Low–Low, 4,699 Low–High, and 2,272 High–High reviewer pairs. **E**, Difference in mean first-round question overlap between papers with exactly three and exactly two reviewers, for panels of high-AI reviewers only and for mixed panels. **F**, First-round question overlap of Low–Low and High–High pairs by field. Each point represents one field and one overlap measure, and points above the diagonal indicate greater overlap for High–High pairs. Comparisons between peer review files (left panels of A–C, and E) use two-sided Welch’s $t$-tests, and comparisons within peer review files (right panels of A–C, and D) use two-sided $t$-tests with standard errors clustered by paper. Error bars show 95% confidence intervals in A–E.

The comparison between peer review files shows the same pattern for the number of questions per file (24.70 against 22.45, $P < 0.001$) and total words (1,301.8 against 1,241.0, $P = 0.002$). In this comparison, however, questions are also shorter (56.7 against 61.8 words, $P < 0.001$). Because the number of questions rises more than the total number of words, the comments of reviewers with higher AI use contain more separate points for authors to answer.

More questions do not necessarily mean more distinct concerns, so we then ask whether reviewers with higher AI use raise less diverse questions. We classify each pair of first-round reviewers of the same paper as Low–Low (two low-AI reviewers, $n = 3,188$), Low–High (one low-AI and one high-AI reviewer, $n = 4,699$) or High–High (two high-AI reviewers, $n = 2,272$), and measure the overlap between their questions with three semantic and three lexical measures. Question overlap is the percentage of a reviewer’s questions for which the other reviewer raised a question with similarity at or above a fixed threshold, averaged over the two reviewers (Methods). Across the six measures, mean question overlap is highest for High–High pairs and lowest for Low–Low pairs, with High–High pairs exceeding Low–Low pairs by about 4 to 6 percentage points (Fig. 3D). Pairs of reviewers with higher AI use therefore ask questions that are more similar to each other in meaning and wording, that is, less diverse. High–High pairs overlap more than Low–Low pairs in most combinations of field and measure (Fig. 3F).

The number of reviewers could also affect question overlap, so we compare papers with two reviewers with those with three, separately for panels made up only of high-AI reviewers and for mixed panels that also include a low-AI reviewer. For each paper with two reviewers, we use the overlap of its single reviewer pair. For each three-reviewer paper, we average overlap across its three reviewer pairs. Mean pairwise overlap does not differ significantly by the number of reviewers in either the High-only comparison (High–High–High vs. High–High, 117 vs. 203 papers) or the mixed comparison (High–High–Low vs. High–Low, 355 vs. 473 papers, Fig. 3E). Average question overlap is therefore similar for two and three reviewers, and inviting a third reviewer does not make the questions of high-AI reviewers more diverse.

## Questions from high-AI reviewers favor general evaluation criteria over manuscript-specific details

Reviewers with higher AI use may also differ in what their questions address. Each review question is annotated by the LLM with one or more of ten question-type labels and one or more of eleven location labels (Methods). We then compare these labels between high-AI and low-AI reviewers of the same peer review file. High-AI reviewers devote a larger share of their first-round questions than low-AI reviewers to experimental design and rigor, reproducibility and transparency, data analysis and interpretation, and conclusions and claims, and a smaller share to presentation and clarity and to literature and context (Fig. 4A; $n = 3,245$ files). By location, compared with low-AI reviewers, high-AI reviewers direct a larger share of their questions to the Methods, Results, figures and tables, and Conclusion, and a smaller share to the Introduction (Fig. 4B). By question type, high-AI reviewers thus devote more of their questions to general evaluation criteria, such as design, reproducibility and data analysis, and fewer to details specific to the manuscript, such as its presentation and use of prior literature. The shift in location is consistent with this pattern, because design, reproducibility and data analysis are mainly assessed in the Methods, Results and figures.

## High-AI reviewers are less positive, rebuttals have grown more positive, and tone converges across rounds

In addition to the number and diversity of reviewer questions, the exchange between reviewers and authors also carries a tone, and the wording of author responses has been associated with the tone of reviewers’ subsequent comments[5]. We compute a sentiment score for each reviewer comment and each author response, excluding the first sentence of each response because it usually expresses courtesy or gratitude (Methods). Scores range from $-1$ (most negative) to 1 (most positive).

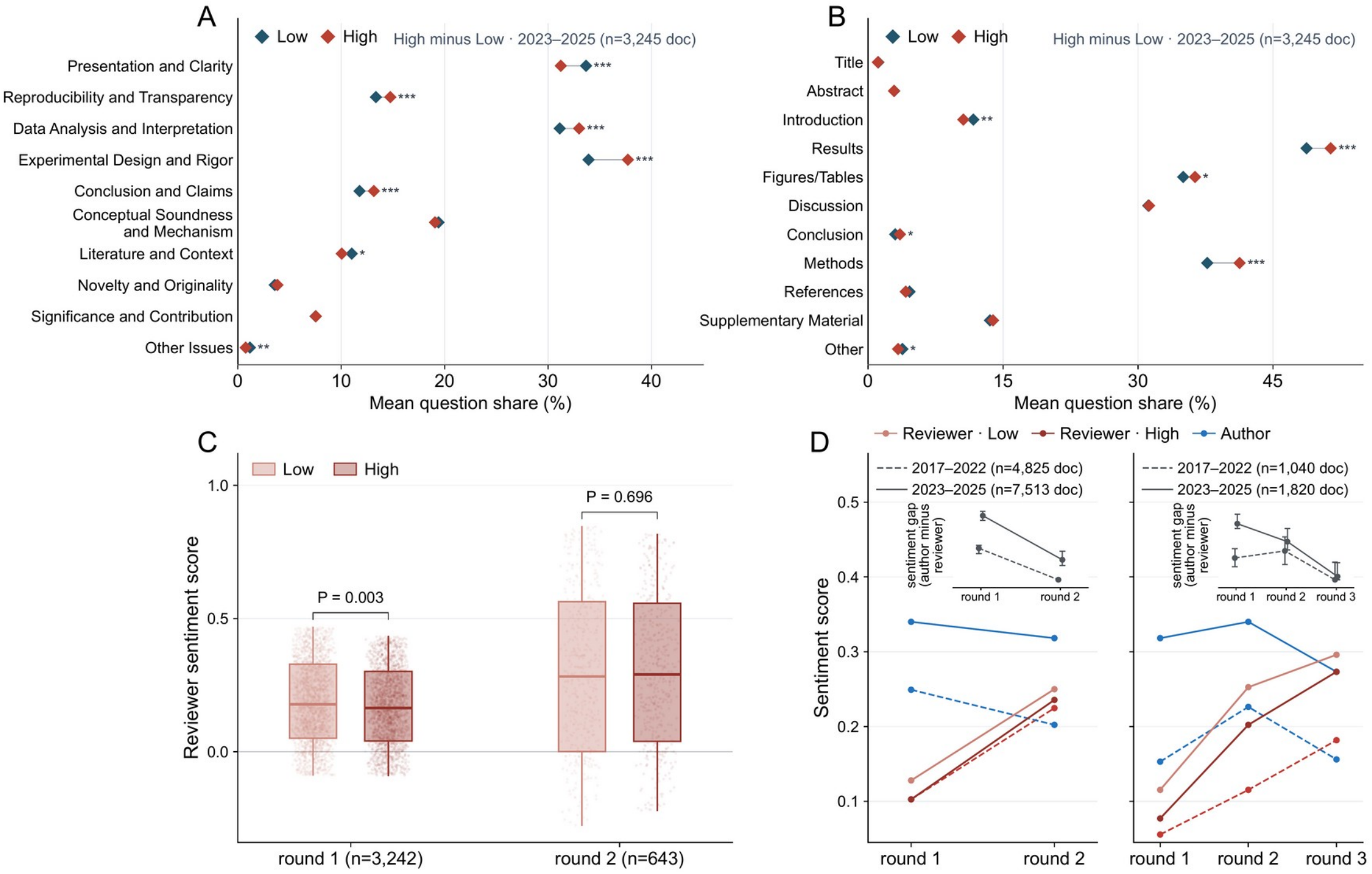

**Figure 4. Content of reviewer questions and tone across review rounds.** **A, B**, Mean share of first-round questions by type (A) and by location (B), for high-AI and low-AI reviewers (High and Low) of the same peer review file, defined as reviewers in the third and first quartiles of reviewer-level AI share in first-round comments, 2023–2025 ($n$ = 3,245 files). Because a question can carry more than one label, the shares of a reviewer’s questions can sum to more than 100%. Asterisks indicate significant differences between high-AI and low-AI reviewers (* $P < 0.05$, ** $P < 0.01$, *** $P < 0.001$). **C**, Sentiment scores of comments by low-AI and high-AI reviewers of the same peer review file in the first and second rounds, 2023–2025. Boxes show the median and interquartile range, and points show individual scores. Sentiment scores range from −1 (most negative) to 1 (most positive). **D**, Median sentiment scores of reviewer comments and author responses by round. The left and right panels show papers with exactly two and three rounds. Dashed lines represent 2017–2022 and solid lines represent 2023–2025. Reviewer scores are shown for all reviewers in 2017–2022 and separately for low-AI and high-AI reviewers (Low and High) in 2023–2025. Blue lines show author responses. Insets show the median sentiment gap, the author’s score minus the score of the reviewer comment it answers, calculated for each question–response pair. Because the gap is calculated for each pair, it differs from the difference between the medians in the main panels. High-AI and low-AI reviewers are compared within peer review files using two-sided paired $t$-tests for question shares (A, B) and two-sided Wilcoxon signed-rank tests for sentiment scores in each review round (C).

High-AI reviewers write less positively than low-AI reviewers of the same peer review file in the first round ($P = 0.003$, $n$ = 3,242 files), although the difference is not significant in the second round ($P = 0.696$, $n = 643$; Fig. 4C). In files with two and three rounds in 2023–2025, high-AI reviewers also have lower median scores than low-AI reviewers in every round (Fig. 4D).

Author responses, by contrast, have become more positive. In peer review files with two rounds (4,825 in 2017–2022 and 7,513 in 2023–2025) and with three rounds (1,040 and 1,820), author responses in 2023–2025 are more positive than in 2017–2022 in every round, and the first-round median in two-round files rises from 0.249 to 0.340 (Fig. 4D). In both periods, author sentiment also changes across rounds. In two-round files, it is highest in the first round and lower in the second. In three-round files, it rises from the first to the second round and falls in the third. This pattern is consistent with the stages of review. While the decision is still open, authors respond positively and use revision to address reviewers’ concerns. When acceptance comes into view in the second of three rounds, their tone becomes even more positive. In the final round, when the manuscript has usually been accepted in principle, their responses become less positive. Reviewer sentiment, in turn, becomes more positive with each round in both periods, as expected when reviewers move toward recommending acceptance of papers that were eventually published.

As a result, the gap between author and reviewer sentiment is smaller in the final round than in the first (Fig. 4D, insets). Because authors now open the exchange more positively while first-round reviewer comments have changed little, the first-round gap in two-round files in 2023–2025 is about twice that in 2017–2022, but by the final round it is small in both periods.

## Discussion

In this study, we traced AI use on both sides of peer review in *Nature Communications* and found that detectable AI use has risen sharply in reviewer comments but has remained low in author responses. Because reviewers and authors write in different styles, we estimated AI use in author responses against reference texts drawn from author responses rather than from reviewer comments (Methods). Even so, this asymmetry does not necessarily mean that authors avoid AI. Authors may edit AI output before responding, and light rewriting makes such text hard to detect[43]. They may also use AI mainly to revise the manuscript, where its use is already widespread[10,11], and rules on disclosing such use remain unsettled[44]. Reviewers and authors also face different incentives. The former usually write anonymously, whereas the latter typically write under their own names and need a favorable decision on their manuscripts, which may reflect the unequal standing of the two parties in peer review.

Among reviewers, we find that AI use has also become uneven, with reviewers of the same paper differing increasingly in how much they use it. Within the same peer review file, reviewers with higher AI use raised more questions. Because authors must respond to every question in their rebuttal, this increase adds to their workload, consistent with a randomized study in which LLM feedback lengthened both reviews and rebuttals[45]. More questions are not necessarily harmful, as more demanding reviews have been associated with higher later impact[37]. More consequential for peer review is that pairs of reviewers with higher AI use raised more similar questions, in both content and wording (Methods), so that such reviewers brought fewer independent perspectives to the same manuscript. This convergence is in line with evidence that texts written with or by the same AI models become more alike[46–51] and that AI suggestions can shape the views that writers express[52]. Higher-AI reviewers also devoted more of their questions to general evaluation criteria, which suggests that AI assistance may direct attention toward standard checks and away from the particulars of a manuscript. We additionally find that their first-round comments were less positive. Because the first round informs the editor’s initial decision and sets the terms of revision, a less positive tone may increase the pressure on authors, or even lead to rejection.

Despite these findings, our study has limitations. First, the data come from a single multidisciplinary journal, and the growing availability of peer review files at other journals[53] will allow comparisons across journals. Before November 2022, review files were published only when authors chose to do so, and afterwards for all research articles[34]. The rise in AI share over time may therefore partly reflect a change in which papers are included, whereas comparisons within papers are not affected. Second, reviewers who use more AI may differ from their co-reviewers in other respects, such as seniority or expertise, which could affect the questions they raise. Third, our measures are indirect. The sentiment scores rely on a general-purpose English lexicon[54], although the meaning of emotion words differs across languages[55]. The AI share captures word use that resembles LLM output[27]. It cannot separate text generated by AI from text polished by AI or by translation software and may therefore underestimate AI use when the output has been edited[56], especially in author responses.

AI has thus entered peer review unevenly, mainly through reviewers, and it changes what reviewers ask as well as how many questions they ask. Current policies on AI in peer review mainly ask reviewers not to upload manuscripts to AI tools, to protect the confidentiality of unpublished work[21,22]. Our results point to two further considerations for such policies, the number of questions that authors must answer and the independence of reviewers’ judgments. Both bear on how editors invite reviewers and decide which questions require a response, and on whether authors are informed when reviewers have used AI to assess their manuscripts[16,32]. Because reviewer-level AI shares can be estimated from publicly available review files, journals can track these changes as AI use grows, and validated LLM-based assessments of review quality could support such tracking[57]. The narrowing of reviewer concerns matters in particular, because editors invite several reviewers to obtain independent assessments of a manuscript. Journals could also monitor the overlap between reviewers’ questions and, where it is high, ask reviewers to address aspects of the manuscript that others have not covered. Editorial records, which also cover rejected manuscripts, would help to show how reviewers’ AI use relates to rejection and whether editors bear part of the added burden[26]. Our field comparisons rest on the classification of each paper, and data on reviewers’ own fields and first languages would show whether their backgrounds affect AI use and its detection, as detectors misclassify the writing of non-native English speakers[43] and produce many false positives when AI use is rare[58]. Future studies that measure the quality of questions, the length of author responses and the duration of review could show where AI makes peer review more efficient and where it only makes it more demanding, and thus guide forms of peer review in which reviewers work together with AI[59] while preserving the diversity of their concerns and keeping the burden on authors proportionate.

## Methods

### Data

*Nature Communications* has offered authors the option of publishing the peer review file alongside their article since 2016, and has published review files for all research papers submitted from November 2022 onward[34]. Each peer review file contains reviewer comments and author responses from all review rounds. We identify 50,922 papers published between 2017 and 2025 that have peer review files, and randomly sample 22,123 of them in proportion to publication volume. We define the period before 2023 and the period from 2023 onward by the year of publication. Publication year and field are obtained from OpenAlex.

### Structuring peer review files

The PDF files are converted to text using optical character recognition (EasyOCR). An LLM (DeepSeek V4 and V4.1) is then used to identify review rounds and reviewers and to pair each reviewer question with the corresponding author response, yielding 652,900 question–response pairs. To assess extraction quality, we randomly sample a subset of the matched pairs and manually verify them. The manual verification shows high agreement with the LLM-generated matches.

### Estimating the AI share

We adapt the distributional maximum-likelihood method of Liang *et al.*[10,27] to estimate the AI mixture proportion in reviewer comments and author responses. The model treats the observed sentences as draws from a mixture of a human-written reference distribution $P$ and an AI-generated reference distribution $Q$, with mixture weights $1 - \alpha$ and $\alpha$, respectively. The maximum-likelihood estimate of $\alpha$ is given by

$$\hat{\alpha} = \arg\max_{\alpha \in [0,1]} \sum_{i} \log\left[(1-\alpha)P(x_i) + \alpha Q(x_i)\right]. \tag{1}$$

Here, $x_i$ denotes the binary indicators of whether each vocabulary word occurs in sentence $i$. The likelihoods $P(x_i)$ and $Q(x_i)$ are calculated from word-occurrence probabilities estimated separately for each reference corpus. The maximum-likelihood estimate $\hat{\alpha}$ is the estimated proportion of sentences attributable to the AI component under the fitted mixture model. Reviewer comments and author responses differ in purpose and style. Reviewers mostly raise criticisms and requests, whereas authors explain, acknowledge and describe revisions. A single reference model would therefore mistake differences in genre for differences in AI use. We therefore build two separately calibrated reference models, one for reviewer comments and one for author responses, and estimate the AI share of each text type only against its own reference. To construct the reference corpora, we selected 2,473 papers from the pre-2023 sample (29.28%). For each paper, we compile all reviewer comments into one document and all corresponding author responses into another, yielding 2,473 matched document pairs. The original texts form the human reference corpora, and we use an LLM to extract an outline from each text and expand it into a full text for the corresponding AI reference corpus. For each text type, we built a reference vocabulary and estimated sentence-level word-occurrence probabilities from the human and AI corpora to obtain $P$ and $Q$, respectively. We then estimate $\alpha$ separately for the reviewer comments and author responses of each paper and for the comments of each reviewer within each paper. Annual means are reported with 95% confidence intervals from 5,000 bootstrap resamples.

Validations are in progress. Held-out reviewer and author texts from before 2023 are combined with AI-generated counterparts in known proportions between 0% and 25%, and the estimated AI share is compared with the true proportion for short and long texts separately.

## Groups of reviewers and peer review files

For comparisons within peer review files, reviewers are grouped by the quartile of the AI share of their first-round comments in 2023–2025. Reviewers in the first quartile (Low) are compared with reviewers in the third quartile (High) of the same file. For comparisons between peer review files, files of papers published in 2023–2025 are grouped by the AI share of their first-round reviewer comments. Files without detectable AI-assisted text form one group. Among files with a positive AI share, the median of positive values in 2017–2022 and the 80th percentile of positive values in 2023–2025 serve as thresholds separating a low, a high and an extreme group.

## Question type and location

Each review question is assigned by an LLM (DeepSeek V4 and V4.1) to one or more of ten types: presentation and clarity; data analysis and interpretation; experimental design and rigor; reproducibility and transparency; conceptual soundness and mechanism; conclusions and claims; literature and context; significance and contribution; novelty and originality; and other issues. Each question is also assigned to one or more of eleven locations, namely the title, abstract, Introduction, Methods, Results, Discussion, Conclusion, figures and tables, supplementary material, references and other locations. For each reviewer, we compute the share of first-round questions carrying each label and compare these shares between high-AI and low-AI reviewers of the same paper.

## Question overlap between reviewers of the same paper

We restrict the overlap analysis to the first review round, during which reviewers assess the same manuscript version and formulate their comments independently. A paper is eligible if at least two reviewers each raised at least one question in that round.

We compare each pair of questions raised by two different reviewers of the same paper using three semantic measures and three lexical measures. For semantic similarity, we embed each question with UltraBERT, MPNet and mmBERT and compute the cosine similarity between the two embeddings. For lexical similarity, we compare two questions $q$ and $q'$ using ROUGE-1 F1, weighted Jaccard and Dice:

$$\text{ROUGE-1 F1}(q, q') = \frac{2\sum_w \min\{c_q(w), c_{q'}(w)\}}{N_q + N_{q'}}, \tag{2}$$

$$\text{Weighted Jaccard}(q, q') = \frac{\sum_w \min\{p_q(w), p_{q'}(w)\}}{\sum_w \max\{p_q(w), p_{q'}(w)\}}, \tag{3}$$

$$\text{Dice}(q, q') = \frac{2|V_q \cap V_{q'}|}{|V_q| + |V_{q'}|}. \tag{4}$$

Here $c_q(w)$ is the number of times word $w$ occurs in question $q$, $N_q$ is the total number of words in $q$, and $p_q(w) = c_q(w)/N_q$ is the relative frequency of $w$. $V_q$ is the set of distinct words in $q$, so $|V_q|$ is the number of distinct words in $q$ and $|V_q \cap V_{q'}|$ is the number of words that the two questions share. All sums are taken over $V_q \cup V_{q'}$, the combined vocabulary of the two questions.

Let $Q_a$ and $Q_b$ be the first-round question sets of reviewers $a$ and $b$ of the same paper. We match each question in $Q_a$ to its most similar question in $Q_b$ and count it as matched if their similarity reaches the threshold $\tau_k$ for measure $k$. The percentage of matched questions in $Q_a$ gives the first matched percentage. Reversing the roles of $a$ and $b$ gives the second, and the overlap is the average of the two:

$$O_k(a,b) = \frac{100}{2} \left( \frac{1}{|Q_a|} \sum_{q \in Q_a} \mathbf{1}\left[ \max_{q' \in Q_b} s_k(q,q') \geq \tau_k \right] + \frac{1}{|Q_b|} \sum_{q' \in Q_b} \mathbf{1}\left[ \max_{q \in Q_a} s_k(q,q') \geq \tau_k \right] \right), \quad (5)$$

where $s_k(q, q')$ is the similarity between questions $q$ and $q'$ under measure $k$, and $\mathbf{1}[\cdot]$ equals 1 when the condition holds and 0 otherwise. For each measure, we set $\tau_k$ to the 80th percentile of positive similarity scores for first-round question pairs from different reviewers of the same paper in 2017–2025, with each paper weighted equally. A higher $O_k(a, b)$ indicates that a larger share of each reviewer’s questions has a match among the other reviewer’s questions. Reviewer pairs are classified as Low–Low, Low–High or High–High by the quartile groups defined above. To assess the role of panel size, we compare the mean overlap of papers with exactly three reviewers, averaged over their three reviewer pairs, with that of papers with exactly two reviewers, separately for panels of high-AI reviewers only and for mixed panels.

### Sentiment

We exclude the first sentence of each author response before scoring because it often contains expressions of courtesy or gratitude. We then score each reviewer comment and author response with VADER[54], whose compound score ranges from −1 (most negative) to 1 (most positive). For each review round and period, we summarize the scores of reviewer comments and of author responses separately by their medians, because the scores can be negative or positive and the median captures their central tendency. The sentiment gap is calculated for each question–response pair as the score of the author response minus the score of the reviewer comment it answers, and the median gap is reported for each round and period. Because the gap is calculated for each pair, its median differs from the difference between the median scores of author responses and reviewer comments. The analysis across rounds includes only peer review files with exactly two or three review rounds.

## Data availability

The peer review files analyzed in this study are publicly available on the *Nature Communications* website.

## Author contributions statement

Y.X. conceived the study. All authors contributed to the design of the study. K.D. and C.J. curated the datasets. K.D., C.J. and Y.B. performed the analysis. K.D., C.J., Y.X. and A.Z. contributed to the interpretation of the results. C.J. and Y.X. wrote the manuscript, with Y.X. as the lead writer. K.D. and A.Z. revised the manuscript. A.Z. supervised the project. K.D. and C.J. contributed equally to this work.

## Additional information

**Competing interests** The authors declare no competing interests.